\documentclass[letterpaper]{article} 
\usepackage{aaai2027}  
\usepackage[hyphens]{url}  
\usepackage{graphicx} 
\usepackage{natbib}  
\usepackage{caption} 
\usepackage{booktabs}
\usepackage{amsmath}
\usepackage{tabularx}
\usepackage{array}
\title{TRACE: An Auditable LLM-Guided Composition Design
System for Ultrahigh-Temperature Alloys}
\author{
    Xinyu Yan\textsuperscript{\rm 1},
    Mohan Liu\textsuperscript{\rm 1},
    Kyosuke Yoshimi\textsuperscript{\rm 1}\corresponding
}
\affiliations{
    \textsuperscript{\rm 1}Department of Materials Science,
    Graduate School of Engineering, Tohoku University\\
    6-6 Aramaki Aza Aoba, Aoba-ku, Sendai 980-8579, Japan\\
    kyosuke.yoshimi.d1@tohoku.ac.jp
}
\begin{document}

\maketitle

\begin{abstract}
Composition design for ultrahigh-temperature alloys still relies largely on trial and error within vast composition spaces. Differences in test conditions, material states, and characterization methods across studies hinder the translation of published findings into practical design guidance. Here we present TRACE, a literature-based system for designing Mo--Si--B-based ultrahigh-temperature alloys. TRACE converts heterogeneous literature evidence into composition--property rules linked to their sources. The rules bound the candidate space, and a CALPHAD-based composition screen precedes the scoring of oxidation resistance and room-temperature toughness. Language models extract evidence and audit the shortlist, whereas all other steps follow predefined numerical procedures. TRACE sampled 50,000 of the $3.08 \times 10^{7}$ compositions in the Super MoSiBTiC design space and selected 15 candidates for audit. In a four-way ablation study, the literature-derived design space achieved a screening pass rate 3.38 times that of the same space without the literature-derived bounds. The ranking reproduced the known trade-off between oxidation resistance and room-temperature toughness. Only one of the 15 candidates had positive point-estimate support for both properties. The language-model audit, run ten times per candidate and aggregated by majority rule, advanced six candidates and held nine. TRACE is being piloted at Tohoku University, where the first three advanced candidates have been arc-melted and homogenized alongside a reference alloy.
\end{abstract}

\begin{links}
     \link{Datasets}{https://github.com/YanxInyUu/trace-data}
 \end{links}

\section{Introduction}
The development of ultrahigh-temperature structural materials is constrained by experimental cost and time. Each candidate composition must undergo melting, heat treatment, microstructural characterization, and high-temperature testing, which together require weeks of furnace and testing capacity. The design space considered in this study contains approximately $3 \times 10^{7}$ possible compositions. The selection of a small subset for subsequent synthesis still relies primarily on expert judgment. Although the literature could inform such decisions, relevant composition--property relationships are dispersed across hundreds of papers in natural-language form, and their conditions of applicability are often incompletely reported.

Existing approaches fall short in three ways. First, literature-mining systems often represent a property as an attribute of a composition, omitting the experimental context that defines each observation \cite{schilling2024}. Results obtained under different conditions can then end up in one field with contradictory values. Second, language-model agents for chemistry and alloy design are commonly evaluated within the knowledge bases or simulation environments that generated their candidates \cite{bran2024,ghafarollahi2025}. Such evaluations cannot show whether the candidates remain valid outside those environments. Third, existing approaches provide limited information on where their recommendations apply, what evidence supports them, and how uncertain they are \cite{simkute2024}. Without this information, experts cannot judge whether a recommendation is worth weeks of melting and testing.

This paper presents TRACE (\textit{\textbf{T}raceable \textbf{R}easoning for \textbf{A}uditable \textbf{C}omposition \textbf{E}ngineering}), a literature-based system whose rules and scores can all be traced to the source text. TRACE ties each extracted fact to a verbatim quotation and locator, generates candidates without reference to their scores, and computes every score with fixed formulas. We apply TRACE to Super MoSiBTiC alloys to improve oxidation resistance without sacrificing room-temperature toughness.

The contributions of this work are as follows:

\begin{itemize}
\item \textbf{Pilot application.} For Super MoSiBTiC alloys, TRACE narrowed 50,000 sampled compositions to 15 candidates and produced a phased experimental plan. The first three alloys have been arc-melted and homogenized alongside a reference alloy.

\item \textbf{Design choices.} We weight each rule by how closely its reported conditions match the target, score oxidation and toughness separately, and use their Pareto ranking as one input to five selection strategies.

\item \textbf{Deployment lessons.} The Tohoku University pilot yielded two practices for the next cycle: pairing each support index with its evidence weight and testing candidates against matched controls when CALPHAD (calculation of phase diagrams) coverage is missing.

\end{itemize}

\section{Alloy Design Context and Challenges}
\label{sec:context}
\paragraph{The target system.} Mo--Si--B alloys comprise a ductile Mo solid-solution phase (Mo$_{\mathrm{ss}}$) and stable high-temperature intermetallic phases, including Mo$_3$Si and Mo$_5$SiB$_2$ (T$_2$), and exhibit melting temperatures above 2000\,$^\circ$C \cite{sakidja2008,lemberg2012}. The addition of Ti and C produces TiC-reinforced MoSiBTiC alloys \cite{miyamoto2014}. Under vacuum at 1400\,$^\circ$C and 137~MPa, MoSiBTiC exhibited a creep rupture life of approximately 400~h \cite{kamata2018}. Its room-temperature toughness, however, relies on ductile-phase toughening by the Mo$_{\mathrm{ss}}$ phase \cite{moriyama2017}. Increasing the Si and B contents to form a protective borosilicate scale reduces the volume fraction and connectivity of that phase \cite{lemberg2012}. In addition, the Mo$_{\mathrm{ss}}$ phase is susceptible to pesting oxidation near 700\,$^\circ$C, where rapid formation and volatilization of MoO$_3$ occur before a continuous protective scale is established \cite{paswan2007}. Because the same elements control both properties, improving one usually degrades the other.

\paragraph{Context-dependent evidence.} For Al-containing Mo--Si--B alloys, \citet{paswan2007} reported severe pesting near 700\,$^\circ$C and large mass loss at 800--900\,$^\circ$C, whereas \citet{liu2022} found that higher Al content improved oxidation resistance and suppressed pesting at 800\,$^\circ$C. The studies differ in composition, processing route, and exposure, so their contrasting results cannot be reduced to a single rule for Al.

\paragraph{Scale of the composition space.} The Super MoSiBTiC design space retains the Mo--Si--B matrix while allowing variations in Ti (including zero), C, and at most one of nine additional elements (Nb, Cr, Zr, Al, V, W, Fe, Hf, and Y). Discretization at 1~at.\% resolution results in approximately $3.08 \times 10^{7}$ compositions.

\section{Related Work}

\paragraph{Data-driven materials design.} Bayesian, physics-informed, and iterative optimization methods identify promising compositions in large alloy design spaces \cite{Padhy2024,Kwon2025,Paramore2025}, and inverse design generates experimental candidates from literature and databases \cite{Rousseau2026}. These methods require sufficiently consistent data for model fitting, whereas alloy-design evidence in the literature is often heterogeneous and context-dependent.

\paragraph{Literature extraction and tool-augmented reasoning.} Literature mining has progressed from chemistry-aware NLP pipelines \cite{swain2016} to unsupervised word embeddings that recover latent materials knowledge from scientific text \cite{tshitoyan2019}, and more recently to large-language-model-based structured information extraction \cite{schilling2024}. These studies are commonly evaluated at the extraction level, while the provenance of the extracted evidence is less often preserved through subsequent design decisions. ReAct integrates language-model reasoning with tool use, allowing intermediate decisions to be informed by external computations and observations \cite{yao2023}. Tool-augmented agents now plan chemistry tasks~\cite{bran2024} and design alloys with physics-based simulations~\cite{ghafarollahi2025}, but in these systems the language model also proposes the candidates. TRACE instead confines the language model to rule extraction and a bounded post-ranking ReAct audit, where it retrieves and interprets predefined numerical outputs and contextual evidence.

\paragraph{Composition design for refractory alloys.} Refractory-alloy composition design requires consideration of phase stability, alloying behavior, and microstructural evolution \cite{sakidja2008,senkov2018}. CALPHAD provides a well-established means of screening phase stability before experiments \cite{lukas2007}. In practice, empirical knowledge enters CALPHAD-based design through expert judgment.

\begin{figure}[t]
\centering
\includegraphics{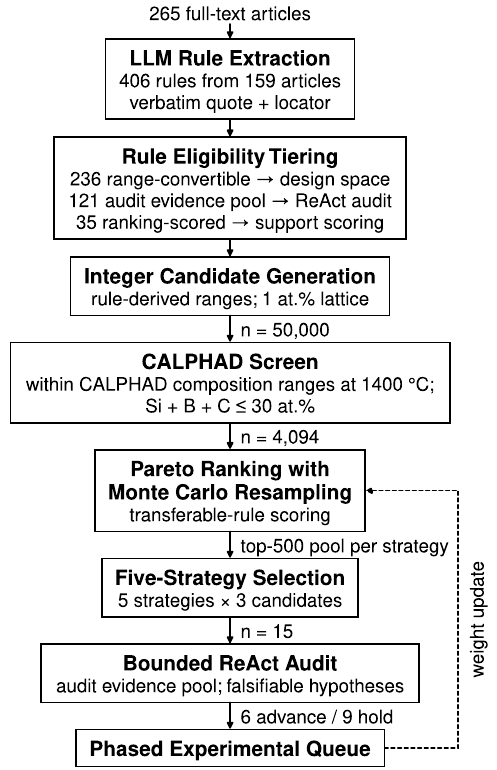}
\caption{Overview of the TRACE pipeline. Arrow labels indicate candidate counts
or pool sizes. The dashed path denotes feedback from experiments to rule weights.}
\label{fig:trace-overview}
\end{figure}

\section{Workflow and Methods}

\subsection{Workflow Overview}

Figure~\ref{fig:trace-overview} summarizes the TRACE workflow for converting literature evidence into experimentally prioritized alloy candidates. Composition--property rules extracted from the literature (Section~\ref{sec:provenance}) bound the composition space, and CALPHAD screening removes candidates outside the sampled
composition envelope (Section~\ref{sec:space}). The remaining candidates are scored and ranked (Section~\ref{sec:scoring}), and a shortlist is selected and audited (Section~\ref{sec:prioritization}). Language models extract rules and audit the shortlist, while deterministic procedures govern screening, scoring, Pareto analysis, and shortlist construction. All eligibility criteria (Appendix~\ref{app:tiering}) were fixed before candidate generation.

\subsection{Rule Extraction and Provenance}
\label{sec:provenance}
The corpus comprised 265 full-text Elsevier articles in XML format, parsed into paragraphs, tables, and captions with stable locators. Rules were extracted with a large language model (\texttt{gpt-5.6-luna}), which processed one article per request under a strict JSON schema. Each rule was stored as a structured record of its provenance, design variable, measured values, and applicability conditions. Observed facts required a verbatim quotation and locator, whereas transfer hypotheses (inferred applicability to other conditions) carried none. Each quotation was checked for an exact match within the cited block after normalizing Unicode forms, whitespace, dashes, and quotation marks. For quotations still unmatched, the check was repeated using only the letters and digits in both texts. Two or more verified measured points qualified as \emph{measured series}, one such point as \emph{single point}, and a verified author-stated trend alone as \emph{author assertion}. All remaining cases were graded \emph{unwarranted}.

The library comprised 406 oxidation and toughness rules from 159 articles, linked to 572 quoted source facts. Three nested subsets serve different roles: 236 rules define the exploration ranges, 121 of these form the audit evidence pool, and 35 of those are used for scoring (Appendix~\ref{app:tiering}). The rule library is publicly available, with the source DOI and locators of every rule.
\subsection{Composition-Space Construction and CALPHAD Screening}
\label{sec:space}
The literature-derived composition ranges were combined with expert constraints on Mo, C, and the added element to define the exploration space. Candidates were generated on a 1~at.\% integer lattice with compositions summing to exactly 100~at.\%. Candidates with the same constituent elements (e.g., Mo--Si--B--Ti--C--Al) form a family, and each family's sampling quota was set by its number of lattice points.

A candidate projected onto the Mo--Si--B--Ti--C system was retained if (i) $\mathrm{Si}+\mathrm{B}+\mathrm{C}\leq 30$~at.\% and (ii) each elemental content lay within the range spanned by the CALPHAD compositions sampled at 1400\,$^\circ$C. The screen checks composition only; phase constitution is left to experiment.
Coverage of the screening database is recorded per candidate at three levels: \emph{direct}, when every element is assessed in the database; \emph{surrogate}, when an element is mapped onto an assessed analog; and \emph{uncovered}, when an element is absent from the database and is removed before screening. The database covers Mo--Si--B--Ti--C directly and Nb, Cr, and Zr through surrogates. Al, V, W, Fe, Hf, and Y are uncovered. Coverage level affects only the conservative and exploratory strategy merits (Section~\ref{sec:prioritization}).
\subsection{Evidence-Weighted Support Scoring}
\label{sec:scoring}
Candidates were scored and Pareto-ranked using separate literature-support indices for oxidation resistance and room-temperature toughness. The target conditions are arc-melted bulk alloys, oxidation in air at 800\,$^\circ$C, and toughness near 25\,$^\circ$C. For rule $r$ and candidate $i$, the signed support $u_{ir}\in[-1,1]$ is positive when the candidate lies on the side the rule associates with better performance for the objective and negative on the opposing side.

Each signed term is discounted by a rule weight
\begin{equation}
w_{ir}=\prod_{d\in\mathcal{D}}\delta^{(d)}_{ir},\qquad \delta^{(d)}_{ir}\in[0,1],
\label{eq:weight}
\end{equation}
where $\mathcal{D}$ is a fixed set of eleven applicability and evidence factors: processing route, temperature, atmosphere, system relationship, same-route transferability, fixed background, composition family, evidence range, evidence grade, evidence type, and extraction confidence. Each factor equals 1 for a matched condition and applies a predefined discount for each level of mismatch, so a fully applicable rule with full extraction confidence has $w_{ir}=1$. Rule $r$ is applicable to candidate $i$ when $w_{ir}>0$. Discrete factors use categorical mappings, continuous factors use piecewise functions of the gap between the reported and target conditions, and extraction confidence is taken from the source record; all values were set a priori (Table~\ref{tab:weights-full}).

We aggregate the rules of each paper and cap the paper's total weight:
\begin{equation}
E_{ip}=\frac{\sum_{r\in p} w_{ir}u_{ir}}{\sum_{r\in p} w_{ir}},\qquad
W_{ip}=\min\!\Bigl(1,\ \sum_{r\in p} w_{ir}\Bigr).
\label{eq:paper}
\end{equation}
$E_{ip}\in[-1,1]$ is the weighted mean support of paper $p$, so many rules from one study do not count as independent evidence. The literature-support index for objective $k$ (oxidation or toughness) applies a zero-centered prior:
\begin{equation}
S_{i,k}=\frac{\sum_{p} W_{ip}E_{ip}}{\kappa+\sum_{p} W_{ip}},\qquad \kappa=2.
\label{eq:support}
\end{equation}
The prior $\kappa=2$ shrinks the support indices of weakly supported candidates toward zero: with evidence weight $\Omega_{i,k} = \sum_{p} W_{ip}$, $\lvert S_{i,k} \rvert \le \Omega_{i,k}/(\kappa + \Omega_{i,k})$, so $n$ fully weighted papers in complete agreement give at most $n/(n+\kappa)$. Because discounting never reverses sign, conflicting evidence is retained and pulls a candidate toward zero. Weak but unanimous evidence can thus reach values similar to those of stronger but partly conflicting evidence (Section~\ref{sec:lessons}). A candidate qualified for Pareto ranking only with at least three applicable rules from at least two independent papers for each objective.

In each of 1{,}000 Monte Carlo iterations, \(\kappa\) and each parameter with a perturbation range in Table~\ref{tab:weights-full} were resampled from their respective triangular distributions. The evidence sources were also resampled with replacement before all indices were recomputed. For each candidate and objective, $p_{10}$ is reported as the 10th percentile of the resulting support-index distribution. For a positive point estimate, sign stability is defined as $p_{10}>0$.

\subsection{Shortlist Selection and Audit}
\label{sec:prioritization}
Five strategies ranked the screened candidates by different merits. Oxidation- and toughness-oriented selection favored robust support for the respective objective; balanced selection favored support for the weaker objective and Pareto membership frequency; conservative selection favored familiar compositions and higher CALPHAD coverage; exploratory selection favored novelty, evidence gaps, uncertainty, and lower CALPHAD coverage. From each strategy's top-500 pool, three compositionally diverse candidates were then chosen by family-aware farthest-point sampling, with cross-strategy duplicates replaced by the next farthest point, yielding 15 unique candidates. Within each strategy, the three candidates are then ranked by strategy merit.

We audited each of the 15 candidates with a bounded, read-only ReAct loop that called \texttt{gpt-5.6-luna} with default sampling parameters (Appendix~\ref{app:react}). The model read the 35 ranking-scored rules as the evidence behind each index and used the 86 boundary-context rules to assess mechanisms, transferability, and experimental controls. For each candidate, it wrote an evidence summary for the experimental team, covering supporting and conflicting evidence, key uncertainties, and a falsifiable design hypothesis. It then assigned one of two labels without a numerical threshold: \emph{advance with reservation} or \emph{hold for controls} (defer pending control experiments). Each audit was run ten times with all inputs fixed. A candidate was advanced if more than half of the runs that produced a valid audit report returned \emph{advance with reservation}.

\begin{figure*}[t]
\centering
\includegraphics{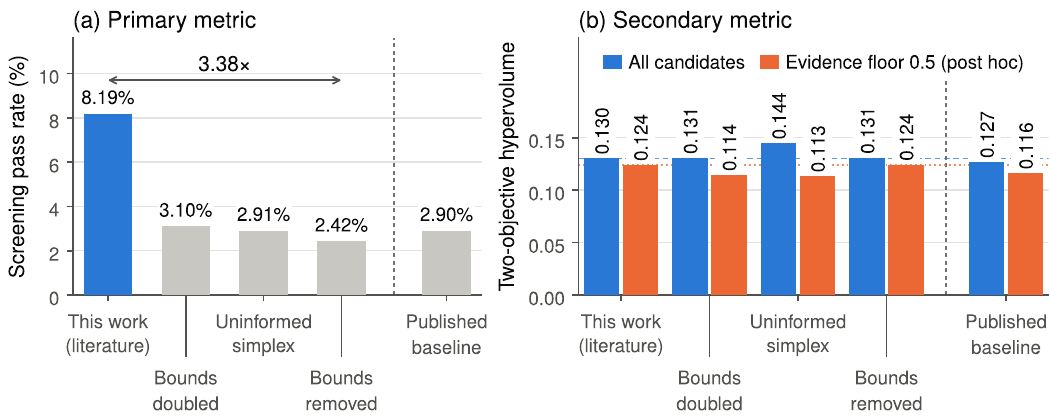}
\caption{Four-way ablation of design-space bounds and a published-composition baseline (per-element ranges of 402 known compositions). (a) Primary metric: the literature-derived space achieved 3.38 times the screening pass rate of the bounds-removed arm. (b) Two-objective hypervolume (reference point $(-0.186, -0.270)$) for all candidates (blue) and the post hoc subset with $\Omega_{i,k} \ge 0.5$ (orange).}
\label{fig:design-space-ablation}
\end{figure*}

\section{Results}

\subsection{Design-Space Reduction and Ablation}
\label{sec:ablation}
Of the 50,000 sampled candidates, 4,094 passed screening, 15 were strategy-selected, and 6 were advanced by the repeated audit (Figure~\ref{fig:trace-overview}). We evaluated the contribution of literature-derived composition bounds using a four-way ablation and a published-composition baseline. All arms shared the 50,000-candidate budget, candidate-family allocation, screening procedure, scoring rules, and Monte Carlo settings; only the element bounds differed. The primary metric was the screening pass rate, defined as the fraction of sampled candidates that passed the CALPHAD screen (Section~\ref{sec:space}).

As shown in Figure~\ref{fig:design-space-ablation}(a), the literature-derived design space achieved a screening pass rate of 8.19\%, compared with 3.10\% for doubled bounds, 2.91\% for the uninformed simplex, and 2.42\% when the literature bounds were removed but the expert constraints were kept. This is a 3.38-fold increase over the bounds-removed arm. The published-composition baseline sampled within the per-element ranges of the 402 known compositions but used no composition--property rules. These compositions include MoSi$_2$-type and Cr- or Nb-rich alloys, so the sampled ranges are broad. The baseline pass rate was 2.90\%, close to the 2.91\% of the uninformed simplex.

The secondary metric, two-objective hypervolume, was sensitive to weakly supported boundary regions. Across all candidates, the uninformed simplex produced a larger hypervolume than the literature-derived space (0.144 versus 0.130; Figure~\ref{fig:design-space-ablation}(b)), but the Pareto points responsible for this advantage had low evidence weight. When candidates with $\Omega_{i,k} < 0.5$ were excluded in a post hoc sensitivity analysis, the literature-derived space exceeded the uninformed simplex and performed comparably to the bounds-removed arm.

\begin{table*}[t]
\centering
{\small
\setlength{\tabcolsep}{5.5pt}
\begin{tabular}{@{}llrrrrrrrl@{}}
\toprule
Composition (at.\%) & Strategy & $S_{\mathrm{ox}}$ & $p_{10}^{\mathrm{ox}}$ & $S_{\mathrm{tg}}$ & $p_{10}^{\mathrm{tg}}$ & P(Par.) & $d_{\mathrm{known}}$ & Adv./valid & Decision \\
\midrule
\textbf{Mo55--Si6--B8--Ti21--C8--Y2}$^{\ddagger}$ & Oxidation & $+0.206$ & $+0.047$ & $-0.153$ & $-0.235$ & 0.169 & 10.49 & 9/10 & advance \\
Mo39--Si9--B1--Ti46--C5 & Oxidation & $+0.131$ & $+0.004$ & $+0.015$ & $-0.103$ & 0.176 & 8.39 & 7/9$^{\mathrm{a}}$ & advance \\
Mo59--Si6--B19--C2--Zr14$^{\dagger}$ & Oxidation & $+0.124$ & $-0.003$ & $-0.109$ & $-0.195$ & 0.001 & 9.90 & 2/10 & hold \\
\addlinespace
\textbf{Mo34--Si11--B1--Ti34--C8--Al12}$^{\ddagger}$ & Toughness & $-0.013$ & $-0.065$ & $+0.119$ & $+0.008$ & 0.248 & 14.66 & 8/10 & advance \\
Mo75--Si2--B19--C1--Zr3$^{\dagger}$ & Toughness & $-0.017$ & $-0.130$ & $-0.005$ & $-0.084$ & 0.002 & 7.59 & 0/10 & hold \\
Mo56--Si8--B1--Ti15--C6--Cr14$^{\dagger}$ & Toughness & $+0.112$ & $-0.035$ & $-0.011$ & $-0.129$ & 0.017 & 18.06 & 0/10 & hold \\
\addlinespace
\textbf{Mo55--Si2--B14--Ti10--C4--Al15}$^{\ddagger}$ & Balanced & $+0.142$ & 0.000 & $-0.010$ & $-0.101$ & 0.282 & 16.31 & 9/10 & advance \\
Mo63--Si2--B1--Ti32--C1--Zr1$^{\dagger}$ & Balanced & $+0.089$ & $-0.015$ & $-0.037$ & $-0.135$ & 0.048 & 8.94 & 2/10 & hold \\
Mo37--Si12--B3--Ti45--C1--W2$^{\ddagger}$ & Balanced & $+0.081$ & $-0.024$ & $-0.037$ & $-0.138$ & 0.002 & 7.26 & 0/10 & hold \\
\addlinespace
Mo40--Si9--B3--Ti44--C4 & Conservative & $+0.096$ & $-0.015$ & $-0.043$ & $-0.131$ & 0.000 & 7.17 & 9/10 & advance \\
Mo72--Si7--B1--Ti12--C8 & Conservative & $+0.009$ & $-0.088$ & $-0.004$ & $-0.107$ & 0.000 & 7.63 & 7/10 & advance \\
Mo59--Si1--B13--Ti23--C2--Al2$^{\ddagger}$ & Conservative & $+0.086$ & $-0.010$ & $-0.146$ & $-0.216$ & 0.000 & 6.63 & 2/10 & hold \\
\addlinespace
Mo31--Si1--B14--Ti36--C3--Cr15$^{\dagger}$ & Exploratory & $+0.015$ & $-0.089$ & $-0.107$ & $-0.183$ & 0.000 & 18.87 & 4/10 & hold \\
Mo50--Si4--B16--Ti7--C9--Nb14$^{\dagger}$ & Exploratory & $+0.139$ & $-0.004$ & $-0.143$ & $-0.222$ & 0.000 & 14.76 & 5/10 & hold \\
Mo81--Si3--B4--C1--Zr11$^{\dagger}$ & Exploratory & $-0.050$ & $-0.191$ & $+0.006$ & $-0.095$ & 0.000 & 10.30 & 2/10 & hold \\
\bottomrule
\end{tabular}
}
\caption{The 15 candidates ranked by merit within each strategy. CALPHAD coverage: $^\dagger$ surrogate, $^\ddagger$ uncovered, unmarked direct. $S$ and $p_{10}$: support index and its Monte Carlo 10th percentile (ox, oxidation; tg, toughness); P(Par.): Pareto membership frequency; $d_{\mathrm{known}}$: distance to the nearest known composition (at.\%); Adv./valid: \emph{advance with reservation} runs / valid runs.
Bold: Phase~A candidates. $^{\mathrm{a}}$ One run yielded no valid report (Appendix~\ref{app:react}).}
\label{tab:candidates}
\end{table*}

\subsection{Oxidation--Toughness Trade-off and Ranking Stability}
\label{sec:tradeoff}
As shown in Table~\ref{tab:candidates}, only one candidate, Mo39--Si9--B1--Ti46--C5, had positive point-estimate support for both objectives ($S_{\mathrm{ox}}=+0.131$ and $S_{\mathrm{tg}}=+0.015$). Across all 4,094 ranked candidates, the median oxidation support index was positive ($+0.063$), whereas the median toughness support index was negative ($-0.114$). Among the 15 selected candidates, the two indices were negatively correlated ($r=-0.541$). This pattern is consistent with the established oxidation--toughness trade-off in Mo--Si--B-based alloys.

Across the 1{,}000 Monte Carlo iterations (Section~\ref{sec:scoring}), the balanced-strategy ranking had a median Spearman correlation of 0.649 with the nominal ranking (minimum 0.063), and the median Jaccard overlap of the top-500 candidate sets was 0.305 (minimum 0.035). No candidate retained positive $p_{10}$ values for both objectives. The literature evidence locates the trade-off region worth testing but does not single out a composition that is robustly better on both objectives.

\subsection{Audit Outcomes}

Agreement across the ten audit runs was moderate (Fleiss' $\kappa = 0.42$). Majority labels were nevertheless stable: when each candidate's valid runs were resampled with replacement, the label flipped with a probability below 5\% for 12 of the 15 candidates, including all three Phase~A candidates. In aggregate, the labels followed within-strategy merit rank: top-ranked candidates were advanced in 39 of 50 runs, second-ranked candidates in 21 of 49, and third-ranked candidates in 6 of 50. For each strategy, the auditor had access to the strategy merits and CALPHAD coverage of all three candidates, as well as the strategy-level risk label (Table~\ref{tab:audit-prompt}). The observed agreement therefore indicates internal consistency between the audit labels and the ranking. Under the majority rule, 6 candidates (4 top-ranked and 2 second-ranked) were advanced and 9 held. One candidate split evenly (5 of 10) and was held. The 15 shortlisted
candidates span eight alloy families, and the advanced candidates retain three of them: Y-containing, Al-containing, and addition-free. The held candidates, which include every member of the other five families, will not be synthesized in this cycle but will be rescored after the Phase~A results are incorporated.

\subsection{Blinded Expert Assessment}
\paragraph{Rule extraction.} Two Mo--Si--B alloy researchers independently annotated all 35 ranking-scored rules (17 oxidation, 18 toughness; 27 papers). Blinded to the TRACE labels, they assigned the response direction and shape from the source text. Inter-rater agreement was 80.0\% (Cohen's $\kappa = 0.73$), and TRACE agreed with the two raters in 82.9\% ($\kappa = 0.76$) and 71.4\% ($\kappa = 0.62$) of rules. All three comparisons use $n = 35$ and count abstentions as disagreements. Of the 28 rules on which both raters agreed, TRACE matched 25. No comparison yielded opposite effect directions (improvement versus degradation). At the rule level, TRACE agreed with the experts about as often as the experts agreed with each other.

\paragraph{Candidate comparison.} Three Mo--Si--B alloy researchers who were not involved in building TRACE independently compared 30 candidate pairs per objective. Pairs were drawn from 3{,}721 of the 4{,}094 ranked candidates, excluding the 15 selected candidates and those without an added element, and stratified by support-index separation ($|\Delta S|>0.15$, $0.05$--$0.15$, and $<0.05$; 10 pairs each). Each pair was presented as two composition vectors without scores, strategy labels, or audit outcomes, and raters selected the composition expected to perform better or declined to judge. Inter-expert agreement was moderate for oxidation (Fleiss' $\kappa = 0.525$) and substantial for toughness ($\kappa = 0.730$), with abstention rates of 13.3\% and 16.7\%, respectively. The composition with the higher point-estimate support index matched the expert majority in 53.8\% (14/26; pair-bootstrap 95\% CI 35.7--73.1\%) of oxidation pairs and 64.0\% (16/25; 44.0--82.8\%) of toughness pairs, compared with 69.2\% and 60.0\% for single-rule baselines ranking by Si+B content and Mo content (McNemar's test: $p = 0.454$ and $1.000$), respectively. At this sample size, neither support index was distinguishable from chance or from its baseline.

\section{Pilot Deployment and Experimental Qualification}

\subsection{Deployment Setting and Phased Plan}
\label{sec:pilot}
Phase~A comprises the highest-ranked candidate from each of the three objective-driven strategies (oxidation-oriented, toughness-oriented, and balanced): Mo55--Si6--B8--Ti21--C8--Y2, Mo34--Si11--B1--Ti34--C8--Al12, and Mo55--Si2--B14--Ti10--C4--Al15. Each received the most \emph{advance with reservation} labels within its strategy. Together they cover the Si (2--11~at.\%) and B (1--14~at.\%) ranges of all six advanced candidates. These two elements control borosilicate-scale formation. The three alloys were arc-melted and homogenized under matched conditions in the same batch as a first-generation MoSiBTiC reference alloy (Mo65--Si5--B10--Ti10--C10, at.\%), which serves as the control. Two of these alloys exceed the Al levels studied by \citet{liu2022}, making the conflicting Al evidence of Section~\ref{sec:context} particularly relevant to their experimental qualification. Phase~A will test whether each candidate's support index, relative to that of the reference alloy, predicts the sign of the measured difference. For each Phase~A composition, the phase assemblage will be predicted using CALPHAD with a thermodynamic database that includes Al and Y. The other three advanced candidates, all addition-free and directly covered by the screening database, form Phase~B, so Phases~A and B together cover all three advanced families.

\subsection{Transition to Experimental Qualification}

We will oxidize the Phase~A alloys isothermally in laboratory air at 800\,$^\circ$C for 100~h and report mass change per unit area, oxide-scale thickness, and metal recession. Room-temperature fracture toughness will be evaluated by four-point bending. SEM and XRD will characterize the phases and oxide scales, and the identified phases will be compared with CALPHAD predictions.

Measured outcomes will subsequently inform versioned updates of the rule weights and evidence corpus. Any revision to the design model or acceptance criteria will be documented and fixed before the next experimental cycle.

\section{Lessons from Pilot Deployment}
\label{sec:lessons}
\paragraph{Report evidence weight next to every support index.}
The hypervolume analysis (Section~\ref{sec:ablation}) showed that meeting the minimum rule count does not imply strong literature support. Candidates at the threshold of three applicable rules from two papers could obtain support indices comparable to those of better-supported candidates despite evidence weights $\Omega_{i,k}$ as low as 0.22. The next release will report the evidence weight alongside each support index and fix a minimum evidence weight before candidates are generated.
\paragraph{Measure what CALPHAD does not cover.}
Coverage influenced shortlist selection only through the conservative and exploratory strategies, yet audit outcomes differed by coverage level. All seven surrogate candidates were held, whereas three of five uncovered and all three direct candidates advanced, partly mirroring merit rank. The split may reflect both literature evidence and the coverage information available to the auditor. The three Phase~A candidates, drawn from objective-driven strategies, are all uncovered (Section~\ref{sec:pilot}). In the next cycle, selected candidates will be tested against a common MoSiBTiC reference and compositionally matched controls under identical processing and testing conditions.

\section{Conclusion and Future Work}
For Super MoSiBTiC alloys, TRACE extracted source-linked rules with expert-level agreement, used them to raise the screening pass rate from 2.42\% to 8.19\%, and reproduced the known oxidation--toughness trade-off. In the Tohoku University pilot, it narrowed 50,000 sampled compositions to six advanced candidates.

Beyond Phase~A, we will validate TRACE retrospectively on held-out studies, audit the extracted rule fields against expert annotations, and compare the audit labels with expert decisions. We will use the results to recalibrate the rule weights before the next cycle. We will also expand the role of language models while keeping every score deterministic. The audit will use retrieval-augmented generation over full-text passages in addition to rule records, and the expert-annotated rules will serve as in-context examples or fine-tuning data for extraction. Extending the CALPHAD database to Al and Y will improve coverage. A predefined audit criterion will make the workflow easier to reproduce and compare.

\section*{Acknowledgments}
This work was supported by a Grant-in-Aid for Scientific Research (A) from the Japan Society for the Promotion of Science (JSPS) [grant number 21H04606] and the MEXT Program: Data Creation and Utilization Type Material Research and Development Project [grant number JPMXP1122684766].

\bibliography{Reference}

\begin{thebibliography}{1}
\bibitem[{Hatakeyama et~al.(2020)Hatakeyama, Ida, Sekido, and Yoshimi}]{hatakeyama2020}
Hatakeyama, T.; Ida, S.; Sekido, N.; and Yoshimi, K. 2020.
\newblock Significant Improvement of the Oxidation Resistance of MoSiBTiC-Based Multiphase Alloys by Ti Enrichment.
\newblock \emph{Corrosion Science}, 176: 108937.

\bibitem[{Majumdar et~al.(2015)Majumdar, D{\"o}nges, Gorr, Christ, Schliephake, and Heilmaier}]{majumdar2015}
Majumdar, S.; D{\"o}nges, B.; Gorr, B.; Christ, H.-J.; Schliephake, D.; and Heilmaier, M. 2015.
\newblock Mechanisms of Oxide Scale Formation on Yttrium-Alloyed Mo-Si-B Containing Fine-Grained Microstructure.
\newblock \emph{Corrosion Science}, 90: 76--88.
\end{thebibliography}
\appendix
\setcounter{table}{0}
\renewcommand{\thetable}{A\arabic{table}}

\section{Eligibility Tiering of Extracted Rules}
\label{app:tiering}

The 406-rule library contains three nested, role-specific rule sets comprising 236, 121, and 35 rules, respectively. The 236-rule range-defining set is used before candidate generation; the 121-rule audit evidence pool is available to the bounded ReAct audit; and the 35-rule ranking-scored set is defined by the scoring criteria and used for quantitative candidate ranking. The candidate qualification requirement (Section~\ref{sec:scoring}) is applied separately and does not determine membership in these rule sets. The criteria below refer to the information recorded for each rule (Section~\ref{sec:provenance}). The counts and roles are summarized in Table~\ref{tab:tiering-counts}.

\paragraph{Range-defining set (236 of 406 rules).}
A rule is range-defining when its design variable is an element in the 14-element candidate inventory, expressed in at.\%, and its
evidence range contains numerical lower and upper bounds satisfying $L_r\leq U_r$. A zero-width interval is therefore permitted. The set includes every rule meeting these structural requirements, regardless of measurement entity, alloy system, evidence grade, or transferability. Of the 406 rules, 236 met these structural requirements. Their element-wise minima and maxima were used to construct the broad exploration ranges, subject to the expert constraints on Mo, C, and the added element (Section~\ref{sec:space}). The other 170 rules stay in the source library and exclusion log: their lever is not an inventory element, their range is not expressed in at.\%, or they report no numerical range. These rules were not converted or completed to define an interval.

\paragraph{Audit evidence pool (121 of 236 rules).}
The subset was further restricted to rules whose evidence was obtained on bulk alloys, as recorded during extraction. Eligible alloy systems included the target Mo--Si--B--Ti--C system, variants of this system containing additional elements from the candidate inventory, and other compositionally
related Mo-based systems. Evidence grade was used solely to exclude rules classified as \emph{unwarranted}. Conflicting rules were retained when each met the inclusion criteria. These criteria retained 121 of the 236 range-defining rules. The other 115 rules did not satisfy the stricter audit-evidence criteria. These rules remain included in the construction of the broad exploration ranges because range construction uses only the structural criteria above, but they are excluded from the audit evidence pool and from quantitative scoring.
 
\paragraph{Ranking-scored subset (35 rules, all within the audit evidence pool).}
The scoring criteria were applied to the complete 406-rule library; all rules that met them also belong to the audit evidence pool. A rule is eligible for quantitative ranking only when it concerns oxidation or toughness, has a property class whose beneficial direction is unambiguous, uses an inventory element in at.\% as its design variable, describes a bulk alloy in the target system or a target-plus-addition system, lies within the required temperature regime (oxidation at a stated temperature of 600--1000\,$^\circ$C; toughness below 100\,$^\circ$C or at an unstated temperature), is not secondary evidence cited from another study, is not graded as unwarranted, has positive extraction confidence, and has an internally scorable response direction or shape. These candidate-independent tests admitted 39 rules. Applicability was then computed against the 4,094 candidates that passed the CALPHAD screen, and four rules whose applicability was zero for every candidate were dropped, yielding 35 ranking-scored rules: 17 for oxidation and 18 for toughness. They supply the signed support terms $u_{ir}$ and the rule weights $w_{ir}$ used in the literature-support indices. This final step uses only the generated compositions; no support index, rank, or Pareto result enters it.
\paragraph{Boundary-context subset (86 rules).}
The remaining 86 rules in the audit evidence pool are retained as boundary-context evidence. They may inform mechanistic interpretation, expose scope mismatch and counter-evidence, and support falsification tests in the bounded ReAct audit. They do not affect any score, rank, or the 15-candidate selection.

\begin{table}[t]
\centering
\small
\begin{tabularx}{\columnwidth}{@{}>{\raggedright\arraybackslash}p{3.3cm}r>{\raggedright\arraybackslash}X@{}}
\toprule
Rule set or complement & Count & Downstream role \\
\midrule
Selected rule library & 406 & Complete source and exclusion log \\
\addlinespace[4pt]
Range-defining set & 236 & Broad exploration-range construction and candidate generation \\
\addlinespace[4pt]
Audit evidence pool & 121 & Bounded ReAct audit \\
\addlinespace[4pt]
Ranking-scored subset & 35 & Broad-range construction, numerical support indices, and ReAct evidence \\
\addlinespace[4pt]
Boundary-context subset & 86 & Broad-range construction and qualitative ReAct evidence; no numerical scoring \\
\addlinespace[4pt]
Range-defining but not in the pool & 115 & Broad-range construction only; excluded from scoring and the audit evidence pool \\
\addlinespace[4pt]
Not range-defining & 170 & Retained in the source/exclusion log; no exploration range or score \\
\bottomrule
\end{tabularx}
\caption{Nested rule sets and their downstream roles.}
\label{tab:tiering-counts}
\end{table}

\begin{table*}[t]
\centering
\small
\begin{tabularx}{\textwidth}{
    @{}
    >{\raggedright\arraybackslash}p{2.8cm}
    >{\raggedright\arraybackslash}X
    >{\raggedright\arraybackslash}X
    @{}
}
\toprule
Factor & Nominal specification &
Perturbed values [minimum, mode, maximum] \\
\midrule
\multicolumn{3}{@{}l}{\textit{Applicability factors}} \\[2pt]
Processing route &
Same $=1$; castable $=0.90$; different bulk $=0.50$;
computational $=0.35$; unknown $=0.45$; non-bulk $=0$ &
Castable $[0.80,0.90,0.95]$; different bulk
$[0.35,0.50,0.65]$; computational $[0.20,0.35,0.50]$;
unknown $[0.30,0.45,0.60]$ \\
\addlinespace[4pt]
Temperature &
Oxidation: $1$ at 800\,$^\circ$C, decreasing linearly to $0.50$
at 600 and 1000\,$^\circ$C; $0$ if unstated or outside this range.
Toughness: $1$ below 100\,$^\circ$C, $0.70$ if unstated, and $0$
otherwise &
Oxidation edge $[0.40,0.50,0.70]$;
unstated toughness $[0.50,0.70,1.00]$ \\
\addlinespace[4pt]
Atmosphere &
Oxidation: air/O$_2=1$; unstated $=0.50$;
other oxidizing $=0.60$; incompatible $=0$.
Toughness $=1$ &
Fixed \\
\addlinespace[4pt]
System relationship &
Target system $=1$; target plus addition $=0.85$;
otherwise $=0$ &
Target plus addition $[0.70,0.85,0.95]$ \\
\addlinespace[4pt]
Same-route transferability &
High $=1$; medium $=0.75$; low $=0.40$ &
Medium $[0.60,0.75,0.90]$;
low $[0.25,0.40,0.55]$ \\
\addlinespace[4pt]
Fixed background &
No reported background $=0.60$; otherwise $1$ within
2 at.\%, decreasing linearly to $0$ at 6 at.\% &
No-background weight $[0.40,0.60,0.80]$;
full-score threshold $[1,2,3]$ at.\%;
zero-score threshold $[4,6,8]$ at.\% \\
\addlinespace[4pt]
Composition family &
Required element absent $=0$; same family $=1$;
cross-family medium $=0.65$; low $=0.35$ &
Medium $[0.50,0.65,0.80]$;
low $[0.20,0.35,0.50]$ \\
\addlinespace[4pt]
Evidence range &
$1$ inside the reported interval, decreasing linearly to $0$
over $\max(5,U_r-L_r)$ at.\% outside the interval &
Base falloff $[2,5,10]$ at.\% \\
\midrule
\multicolumn{3}{@{}l}{\textit{Evidence factors}} \\[2pt]
Evidence grade &
Measured series $=1$; single point $=0.40$;
author assertion $=0.20$; unwarranted $=0$ &
Single point $[0.25,0.40,0.55]$;
author assertion $[0.10,0.20,0.30]$ \\
\addlinespace[4pt]
Evidence type &
Within-study comparison $=1$; computational $=0.50$;
single-composition observation $=0.35$;
secondary citation $=0$ &
Computational $[0.30,0.50,0.70]$;
single-composition $[0.20,0.35,0.50]$ \\
\addlinespace[4pt]
Extraction confidence &
Recorded confidence $q_r\in[0,1]$ &
$q_r^\eta$, where
$\eta\sim\operatorname{Tri}(0.80,1.00,1.20)$ \\
\bottomrule
\end{tabularx}
\caption{Nominal applicability and evidence factors and their triangular Monte Carlo ranges. Castable: other melting or casting routes and wrought material; different bulk: powder metallurgy and additive manufacturing.
Fixed-background deviation: largest absolute difference (at.\%) from the element contents held fixed in the source study. Cross-family medium and low: transferability level recorded for each rule.}
\label{tab:weights-full}
\end{table*}

\section{Predefined Rule Weights and Sensitivity Analysis}
\label{app:weights}
Table~\ref{tab:weights-full} lists the nominal value and the Monte Carlo range of each factor in Eq.~\ref{eq:weight}. The prior $\kappa$ (nominal value 2) was sampled from $\mathrm{Tri}(1, 2, 5)$. The Monte Carlo analysis of Section~\ref{sec:scoring} used the fixed random seed 20260826. Parameters were sampled independently, and papers were resampled with replacement within each objective.

\begin{table*}[t]
\centering
\footnotesize
\begin{tabular}{@{}*{2}{>{\raggedright\arraybackslash}p{\dimexpr0.5\textwidth-\tabcolsep\relax}}@{}}
\toprule
\textbf{Fixed instructions (summary)} & \textbf{User-message template}\\[2pt]
Record a separate rule for each lever, target property, and test condition.\par
Split each rule into observed facts, the derived trend, the mechanism, and the design hypothesis. Quote the paper for every observed fact, and for the trend or mechanism only when the authors state it; the design hypothesis carries no quotation.\par
\texttt{effect\_direction} is the direction in which the measured number moves; \texttt{observed\_effect} is the shape of the performance response across the tested values.\par
Set the evidence range to the minimum and maximum of the measured values only.\par
Record the alloy system and the kind of object measured as the paper reports them, without judging relevance.
&
\texttt{Extract rules and alloys from the paper below.}\par\vspace{3pt}
\texttt{Every block is preceded by its locator in square brackets. Use those exact locators, and copy quotes character for character from the block you name.}\par\vspace{3pt}
\verb!PAPER {{paper_id}}!\par
\verb!TITLE: {{title}}!\par
\verb!SOURCE: {{journal}} ({{year}})!\par
\verb!DOI: {{doi}}!\par
\verb!KEYWORDS: {{keywords}}!\par\vspace{3pt}
\verb![{{block_locator}}] {{block_heading}}!\par
\verb!{{block_text}}!\par
\textit{(repeated for every block of the article)}\\
\bottomrule
\end{tabular}
\caption{Extraction prompt: summary of the fixed instructions and the complete user-message template.}
\label{tab:extraction-prompt}
\end{table*}
\begin{table*}[t]
\centering
\footnotesize
\begin{tabular}{@{}>{\raggedright\arraybackslash}p{\dimexpr0.43\textwidth-2\tabcolsep\relax}%
                >{\raggedright\arraybackslash}p{0.57\textwidth}@{}}
\toprule
\textbf{(a) Fixed instructions} &
\textbf{(c) User-message template}\\
\cmidrule(r){1-1}\cmidrule(l){2-2}
The 15 candidates and their five strategies have already been fixed by a
deterministic algorithm. You must not reorder or replace candidates, change
their strategies, or alter their compositions.\par\smallskip
All rule IDs must come from the tool outputs in this episode.\par\medskip
\begin{tabular}[t]{@{}>{\raggedright\arraybackslash}p{1.9cm}@{\hspace{6pt}}%
                   >{\raggedright\arraybackslash}p{\dimexpr\linewidth-1.9cm-6pt\relax}@{}}
\multicolumn{2}{@{}l@{}}{\textbf{(b) Audit tools}}\\
\cmidrule{1-2}
Inspect the candidate & Composition, strategy, CALPHAD coverage, distance to
  the nearest known composition ($d_{\mathrm{known}}$), support indices, and Monte Carlo quantiles\\
\addlinespace[4pt]
Inspect the evidence pool & Number of scoring and boundary-context rules
  available to the auditor\\
\addlinespace[4pt]
Retrieve scoring evidence & Contributions of individual scoring rules and
  their source locations\\
\addlinespace[4pt]
Retrieve boundary-context evidence & Boundary-context rules and the position of the
  candidate composition relative to each reported range\\
\addlinespace[4pt]
Compare candidates & Strategy merits, support indices, $p_{10}$, Pareto
  membership frequency, $d_{\mathrm{known}}$, and CALPHAD coverage of the
  three candidates selected under the same strategy\\
\addlinespace[4pt]
Generate local controls & Proposed control compositions with local changes
  of $\pm$1--3 at.\% before screening or rescoring\\
\addlinespace[4pt]
Submit the audit report & Final structured audit report
\end{tabular}
&
\verb!{!\par
\verb!  "candidate_id": "{{candidate_id}}",!\par
\verb!  "fixed_strategy_id": "{{fixed_strategy_id}}",!\par
\verb!  "fixed_risk_level": "{{fixed_risk_level}}",!\par
\verb!  "strategy_goal": "{{strategy_goal}}",!\par
\verb!  "required_actions": [!\par
\verb!    "inspect candidate",!\par
\verb!    "inspect the fixed 121-rule evidence pool",!\par
\verb!    "retrieve oxidation supporting scored rules",!\par
\verb!    "retrieve oxidation opposing scored rules",!\par
\verb!    "retrieve toughness supporting scored rules",!\par
\verb!    "retrieve toughness opposing scored rules",!\par
\verb!    "retrieve oxidation boundary-context-only rules",!\par
\verb!    "retrieve toughness boundary-context-only rules",!\par
\verb!    "compare fixed peers",!\par
\verb!    "state transfer assumptions and key!\par
\hspace*{2.4em}$\hookrightarrow$\,\verb!uncertainties",!\par
\verb!    "propose falsification tests",!\par
\verb!    "submit exactly one hypothesis"!\par
\verb!  ],!\par
\verb!  "fixed_react_evidence_pool": {!\par
\verb!    "boundary_eligible_rules": 121,!\par
\verb!    "ranking_scored_rules": 35,!\par
\verb!    "boundary_context_only_rules": 86,!\par
\verb!    "policy": "all 121 may inform hypotheses;!\par
\hspace*{2.4em}$\hookrightarrow$\,\verb!only 35 may be treated as signed scoring!\par
\hspace*{2.4em}$\hookrightarrow$\,\verb!evidence"!\par
\verb!  }!\par
\verb!}!\\
\bottomrule
\end{tabular}
\caption{ReAct audit of shortlisted candidates. (a)~Excerpts of the fixed
instructions, translated from Chinese. (b)~Tools available to the auditor.
(c)~Complete per-candidate user message. \texttt{fixed\_risk\_level} is a label predefined for each strategy (\texttt{low}, conservative; \texttt{high}, exploratory; \texttt{medium}, the other three) and is shared by the three candidates of a strategy. \texttt{boundary\_eligible\_rules} is the 121-rule audit evidence pool
and \texttt{boundary\_context\_only\_rules} its 86-rule boundary-context subset
(Appendix~\ref{app:tiering}).}
\label{tab:audit-prompt}
\end{table*}

\section{Language Model Prompts and Candidate Audit}
\label{app:react}
Table~\ref{tab:extraction-prompt} summarizes the fixed extraction instructions, Table~\ref{tab:audit-prompt}(a) gives translated excerpts of the audit instructions, and both tables give the complete user-message templates. Double braces mark values supplied for each article or candidate. Typewriter text in these tables is passed to the model verbatim, and $\hookrightarrow$ marks a line wrapped for display. Table~\ref{tab:audit-prompt}(b) lists the seven audit tools and what each returns.

\subsection{LLM Extraction of Literature Evidence}
For each article, the model returned two arrays: \texttt{rules} for composition--property relations and \texttt{alloys} for individual compositions and their measurements.

\paragraph{Worked example and selected output fields.}
After 100~h at 800\,$^\circ$C, alloys containing 46--54 at.\% Ti had oxide layers of 6--7~$\mu$m. The 40 at.\% Ti specimen oxidized completely before 100~h, and the authors estimated its oxide thickness from the specimen dimensions \cite{hatakeyama2020}. The corresponding extraction record reads, in part,
\par\begingroup\footnotesize\ttfamily\raggedright\parskip=0pt
\noindent\hspace*{0.0em}\{\par
\noindent\hspace*{1.04em}\char34{}target\_property\char34{}: \char34{}oxide\_scale\_thickness\char34{},\par
\noindent\hspace*{1.04em}\char34{}tested\_values\_at\_pct\char34{}: [40, 46, 50, 54],\par
\noindent\hspace*{1.04em}\char34{}effect\_direction\char34{}: \char34{}decrease\char34{},\par
\noindent\hspace*{1.04em}\char34{}observed\_effect\char34{}: \char34{}improved\_then\_plateau\char34{}\par
\noindent\hspace*{0.0em}\}\par
\endgroup
The first trend field records the decrease in thickness. The second captures the plateau at higher Ti contents. The schema also separates quoted observations and their source locators from the derived trend, a proposed mechanism, and a hypothesis for transfer to another alloy.

\subsection{ReAct Audit of Shortlisted Candidates}
During the audit, the model obtained the composition and literature evidence through the tools in Table~\ref{tab:audit-prompt}(b).

\paragraph{Worked example from one audit.}
For Mo55--Si6--B8--Ti21--C8--Y2 (at.\%), selected under the oxidation-oriented strategy, the audit returned \emph{advance with reservation}. The evidence for an oxidation benefit came from Mo--Si--B--Y alloys \cite{majumdar2015}, and its transfer to this Ti- and C-containing alloy was uncertain. As controls, the audit proposed 1, 2, and 3 at.\% Y with Si, B, Ti, and C held fixed and Mo adjusted to balance.

\paragraph{Output and validation.}
Each report assigned \emph{advance with reservation} or \emph{hold for controls} and recorded supporting and conflicting evidence, transfer assumptions, uncertainties, and at least two falsification tests. It had to cite at least two boundary-context rules covering both oxidation and toughness. The validator returned reports for correction if they cited evidence the tools had not supplied or used boundary-context rules as scoring evidence. Rule extraction and the audits called \texttt{gpt-5.6-luna} through the OpenAI Responses API with default sampling settings. Each audit was limited to 14 model turns. Across ten runs for each of 15 candidates, the audits took 5--8 turns and produced 149 valid reports in 150 runs. In the remaining run, the model cited an incomplete rule ID and did not resubmit after the validator rejected it.

\begingroup
\renewcommand{\refname}{Appendix References}
\renewcommand{\bibsection}{\section*{Appendix References}}

\endgroup

\end{document}